\documentclass[aps,prd,twocolumn,amsmath,amssymb,floatfix,superscriptaddress,
nolongbibliography,
nofootinbib,preprintnumbers]{revtex4-2}

\pdfoutput=1
\usepackage{bm}
\usepackage{amsfonts}
\usepackage{amssymb}
\usepackage{graphicx}
\usepackage{amsmath}
\usepackage{textcomp}
\usepackage{booktabs}
\usepackage{multirow}
\usepackage{array}
\usepackage{xcolor}
\usepackage{orcidlink}
\usepackage[utf8]{inputenc}
\usepackage{hyperref}
\hypersetup{colorlinks=true,citecolor=blue,linkcolor=red,filecolor=magenta,urlcolor=
blue}

\allowdisplaybreaks[1]

\begin{document}

\title{Linear perturbations, fifth-force bounds and structure growth in
axion-monopole interacting dark energy}

\author{Devaraja Mallesha Naik\orcidlink{0000-0003-2082-697X}}
\affiliation{Department of Mathematics, Government First Grade College Shikaripura,
Shivamogga-577 427, Karnataka, India.}

\author{Emmanuel N. Saridakis \orcidlink{0000-0003-1500-0874}}
 \affiliation{Institute for Astronomy, Astrophysics, Space Applications and
Remote Sensing, National Observatory of Athens, 15236 Penteli, Greece}
 \affiliation{Departamento de Matem\'{a}ticas, Universidad Cat\'{o}lica del
  Norte, Avda. Angamos 0610, Casilla 1280, Antofagasta, Chile}
 \affiliation{CAS Key Laboratory for Research in Galaxies and Cosmology,
School
  of Astronomy and Space Science,
  University of Science and Technology of China, Hefei 230026, China}

\begin{abstract}
Axion-monopole interacting dark energy provides a technically
natural interaction through the Witten effect, which renders
the dark-matter mass dependent on an ultralight axion.
We perform the linear perturbation analysis of this
scenario, deriving the perturbation equations in both
the synchronous and conformal-Newtonian gauges, the adiabatic
initial conditions and the growth equations. We show that
the exact BPS dyon mass reduces the maximum fifth-force strength
relative to the quadratic approximation. Confronting the model
with Planck 2018, DESI DR2 and Pantheon+ data, we obtain the first self-consistent
constraint on the present
unscreened fifth-force strength, namely
$2\mathcal{B}_0^2<5.7\times10^{-3}$ at 95\% C.L.
The fit improves relative to $\Lambda$CDM by
$\Delta\chi^2\simeq-9.4$, although the Bayesian evidence
remains inconclusive. Interestingly, $55\%$ of the posterior
samples exhibit an apparent phantom crossing, while the
reported cosmic birefringence can be accommodated with a
photon anomaly coefficient of order unity. Although the
scenario does not alleviate the cosmological tensions,
its distinct clustering signatures offer promising
directions for observational tests.
\end{abstract}

\maketitle

\section{Introduction}
\label{sec:intro}

Despite the remarkable success of the $\Lambda$ cold dark matter
($\Lambda$CDM) paradigm in describing cosmological observations
\cite{Planck2018VI}, the physical nature of its two dominant
components remains unknown. Dark energy may be dynamical
\cite{Copeland2006}, while dark matter could interact with the
dark-energy sector. These possibilities have attracted renewed
interest in light of the tensions between early- and late-universe
inferences of the expansion rate and the amplitude of matter clustering
\cite{Verde:2019ivm,Perivolaropoulos2022,
Abdalla2022,CosmoVerse2025}.

Furthermore, the recent baryon acoustic oscillation (BAO) measurements
from the Dark Energy Spectroscopic Instrument (DESI) \cite{DESI_DR2},
combined with cosmic microwave background (CMB) and type Ia supernova
data \cite{PantheonPlus,DESY5}, favor a dynamical dark-energy
equation-of-state parameter crossing the phantom divide $w=-1$
within     the parametrization $w(a)=w_0+w_a(1-a)$   \cite{DESI_DR2_DE}.
Although such a crossing cannot be realized by a single canonical
scalar field, an interaction between dark matter and dark energy
can lead to an apparent phantom crossing without introducing
a phantom component
\cite{Lee:2006za,Das2006,Khoury2025,Chakraborty2025,Bhattacharjee:2025xeb,
Guedezounme2026, ChenCline2026,
Antusch2026,Khoury2026}. A phantom-like expansion history may also
arise from an uncoupled ultralight axion \cite{Liu2026}.

Interacting dark-energy scenarios have been extensively investigated,
from coupled quintessence \cite{Wetterich1995,Amendola2000}
to
phenomenological interaction models \cite{Billyard:2000bh,
Zimdahl:2001ar, Cai:2004dk,
delCampo:2008sr,Faraoni:2014vra,Koivisto:2015qua,Kumar:2019wfs,
Paliathanasis:2024jxo,
 Paliathanasis:2025xxm} (for reviews see \cite{Wang2016,Wang:2024vmw}), their
implications
for the Hubble tension \cite{DiValentino2017,Pan:2019gop}, and their confrontation
with DESI data
\cite{Giare2024,Pan:2025qwy,Shah2025,Yang2025,Li2026,
GiareSakstein2026}.
Apart from potential perturbative instabilities in fluid descriptions
\cite{Valiviita2008,Gavela:2009cy}, such scenarios face the theoretical
problem of radiative stability. In particular, quantum corrections
induced by heavy dark-matter particles can overwhelm the potential
of the light scalar field responsible for dark energy
\cite{Bagherian2026}. Possible ways to alleviate this issue include
symmetry-protected mass-varying dark matter \cite{Delaunay2026}, string-motivated
constructions \cite{Obied2026}, entropic considerations \cite{Saridakis:2026vxo} or
modified gravity models \cite{CANTATA:2021asi}.

On the other hand, axions, originally introduced in connection with the strong CP
problem \cite{Peccei:1977hh, Weinberg:1977ma,
Wilczek:1977pj,  Giannotti:2017hny},
have attracted considerable attention in particle physics and
cosmology \cite{Kim:2008hd,Kawasaki:2013ae,Marsh:2015xka,
DiLuzio:2020wdo}. Similarly, magnetic monopoles constitute
well-motivated configurations in gauge theories
\cite{Dirac:1931kp,tHooft1974,Polyakov1974, Patrizii:2015uea,Nishino:2019lqm},
while their dyonic extensions and electric-magnetic duality have
been extensively investigated
\cite{Montonen:1977sn,Weinberg:1983bf,
Seiberg:1994aj,
Balakin:2017nbg,Anosova:2022cjm}.

In this context, a technically natural interacting dark-energy
scenario was recently proposed in \cite{Bagherian2026}, in which
dark matter consists of 't~Hooft-Polyakov monopoles arising from
the breaking of a hidden $SU(2)'$ gauge symmetry to $U(1)'$,
while dark energy is associated with an ultralight axion.
Through the Witten effect \cite{Witten1979,Qi:2008ew,
Fukuda:2020imw,Choi:2022fgx}, the monopoles acquire an electric
charge and hence an axion-dependent mass, leading to potentially
important cosmological implications
\cite{Fischler:1983sc,Sikivie:1984yz,Fan:2021ntg,
Sato:2018nqy,Jeong:2023gjc,Banerjee:2024ykz}.
The monodromy structure of the dyon spectrum protects the
axion potential against large radiative corrections, while
large charge offsets enhance the interaction.
Related studies have examined alternative microscopic realizations
of mass-varying dark matter \cite{Delaunay2026}, as well as dyon
formation and charge relaxation \cite{Yamada2026}.

Interestingly, the background analysis of \cite{Bagherian2026},
using compressed CMB information, revealed an improved fit
to DESI DR2 relative to $\Lambda$CDM. Moreover, a subsequent
dynamical-system analysis \cite{Saridakis2026} showed that
stable late-time de~Sitter attractors require a positive
cosmological constant, identified the matter-era tracking
behavior, and demonstrated that the exact dyon mass suppresses
the coupling relative to the quadratic approximation adopted
in \cite{Bagherian2026}.

Nevertheless, both investigations were restricted to the
background level. The axion-dependent monopole mass gives
rise to a long-range fifth force, which is subject to CMB
and large-scale-structure constraints \cite{Bottaro2024}
and can suppress the growth of unbiased tracers
\cite{Costa2026}. Since the parameter region favored by
the background analysis lies close to the estimated
fifth-force bound \cite{Bagherian2026}, a consistent
perturbation analysis is necessary to assess the viability
of the scenario.

In the present work we perform a complete investigation
of axion-monopole interacting dark energy at the linear
perturbation level. In particular, we derive the perturbation
equations in the synchronous and conformal-Newtonian gauges,
the corresponding gauge transformations and adiabatic initial
conditions, as well as the sub-horizon growth equations.
Moreover, using the exact Bogomol'nyi-Prasad-Sommerfield (BPS)
dyon mass, we show that the maximum unscreened fifth-force
strength is half that obtained from the quadratic approximation.
We implement the scenario in the Boltzmann code \textsc{class}
\cite{CLASS_I,CLASS_II}, restoring the missing lapse terms in
the Newtonian-gauge scalar-field equation.
Finally, we confront the scenario with Planck 2018 CMB
\cite{Planck2018V,Planck2018VIII}, DESI DR2 BAO \cite{DESI_DR2}
and Pantheon+ supernova data with and without SH0ES calibration
\cite{PantheonPlus,Brout2022,SH0ES2022}, extracting constraints
on the monopole fifth force and examining the implications
for structure growth and cosmic birefringence.

The paper is organized as follows. In Sec.~\ref{sec:model}
we present the model and its background dynamics, while in
Sec.~\ref{sec:perturbations} we investigate linear perturbations.
In Sec.~\ref{sec:pheno} we examine the cosmological signatures
of the interaction, and in Sec.~\ref{sec:obs} we extract the
observational constraints. Finally, Sec.~\ref{sec:conclusions}
is devoted to the conclusions.

\section{The axion-monopole dark sector}
\label{sec:model}

In this section we briefly review axion-monopole interacting dark
energy \cite{Bagherian2026}, following the notation of
\cite{Saridakis2026}. In particular, we present the covariant equations and
examine the background evolution, focusing on the axion tracking
behavior, the dark-energy equation-of-state parameter and the
bounds on the coupling strength.

\subsection{Microscopic setup and covariant equations}

Magnetic monopoles constitute interesting dark-matter candidates,
since they can be produced cold and their stability is ensured
by their topological nature. In the scenario of
\cite{Bagherian2026}, the hidden $SU(2)'$ gauge symmetry, with
coupling $e_D$ and fine-structure constant $\alpha_D=e_D^2/4\pi$,
is broken down to $U(1)'$ by an adjoint Higgs field with vacuum
expectation value $v_D$. The resulting 't~Hooft-Polyakov monopoles
\cite{tHooft1974,Polyakov1974} carry a magnetic charge
$q_M=4\pi/e_D$, and in the Bogomol'nyi-Prasad-Sommerfield (BPS)
limit \cite{Prasad1975,Bogomolny1976} their mass reads
\begin{equation}
  m_M=\frac{4\pi v_D}{e_D}.
\end{equation}
Furthermore, the hidden sector contains an axion
$\phi=f_\phi\theta$, with decay constant $f_\phi$, coupled to
the hidden gauge field through the topological term
$(\alpha_D/8\pi)\,\theta\,F'\tilde F'$. Here $F'_{\mu\nu}$ is the hidden gauge-field
strength and $\tilde F'^{\mu\nu}=\frac12\epsilon^{\mu\nu\rho\sigma}F'_{\rho\sigma}$
is its dual, with $\epsilon^{\mu\nu\rho\sigma}$ the Levi-Civita tensor.
Non-perturbative effects
generate the axion potential
\begin{equation}
  V(\phi)=m_\phi^2f_\phi^2\left[1-\cos\left(\phi/f_\phi\right)\right],
  \label{eq:V}
\end{equation}
with $m_\phi^2f_\phi^2\sim v_D^4e^{-2\pi/\alpha_D}$. Hence, for
$\alpha_D\simeq0.044$ the axion becomes sufficiently light to
play the role of dark energy \cite{Bagherian2026}.

The interaction between the two dark sectors arises through
the Witten effect \cite{Witten1979}, according to which a
monopole with integer charge label $n$ acquires an electric
charge
\begin{equation}
  q_e=e_D\left(n-\frac{\theta}{2\pi}\right).
\end{equation}
In the BPS limit the resulting dyon mass is
$m_D=v_D\sqrt{q_e^2+q_M^2}$ \cite{Prasad1975}.
Introducing the mass of the charged hidden gauge bosons $m_W=e_Dv_D$ and using
$m_W/m_M=\alpha_D$, we obtain
 \begin{equation}
  m_D(n,\theta)=m_M\sqrt{1+\alpha_D^2
  \left(n-\frac{\theta}{2\pi}\right)^2}.
  \label{eq:mBPS}
\end{equation}
Expanding up to second order in the electric charge, we recover
the quadratic expression of \cite{Bagherian2026}, namely
\begin{equation}
  m_D\simeq
  m_M\left[1+\frac{\gamma\alpha_D^2}{2}
  \left(n-\frac{\theta}{2\pi}\right)^2\right],
  \label{eq:mquad}
\end{equation}
where $\gamma=1$ in the BPS limit. Note that this approximation
requires $\alpha_D|n-\theta/2\pi|\ll1$, while the effective
monopole theory itself requires $|n|\lesssim\alpha_D^{-1}$
\cite{Bagherian2026}.

Considering a cosmological population of monopoles with charge-state
fractions $f_n$, mean charge $n_e=\sum_nnf_n$ and variance
$\sigma_n^2$, we express its average mass as
$m_M\mathcal{A}(\theta)$. We assume constant fractions $f_n$,
although classical lattice simulations indicate that Julia-Zee
dyons can exchange charge with the surrounding fields and gradually
lose it \cite{Yamada2026} (we will come back on this issue  in
Sec.~\ref{sec:conclusions} below).
Introducing
\begin{equation}
  w\equiv n_e-\frac{u}{2\pi},\qquad u\equiv\theta=\phi/f_\phi,
\end{equation}
the mass-modulation function $\mathcal{A}$ takes the forms
\begin{align}
  \mathcal{A}_{\rm BPS}(u)&=\sqrt{1+\alpha_D^2w^2}
  \qquad(\text{single charge state}),\label{eq:ABPS}\\
  \mathcal{A}_{\rm quad}(u)&=1+\frac{\gamma\alpha_D^2}{2}
  \left(\sigma_n^2+w^2\right).\label{eq:Aquad}
\end{align}
In the following we use the exact BPS expression, considering
the quadratic approximation for comparison.

At cosmological scales we describe the monopole population as
a pressureless fluid with number density $n_M$, four-velocity
$u^\mu$ and field-dependent mass $m(\phi)=m_M\mathcal{A}(\phi)$.
Hence, its energy density reads
\begin{equation}
  \rho_M=n_M\,m_M\mathcal{A}(\phi).
\end{equation}
We quantify the coupling between the two dark sectors through
\begin{equation}
  \beta(\phi)\equiv\frac{d\ln\mathcal{A}}{d\phi},\qquad
  \mathcal{B}\equiv M_{\rm Pl}\beta, \label{eq:beta}
\end{equation}
where $M_{\rm Pl}=(8\pi G)^{-1/2}$ is the reduced Planck mass, with $G$ Newton's
constant, and thus $\mathcal{B}$ is dimensionless. We denote its present value by
$\mathcal{B}_0\equiv\mathcal{B}(\phi_0)$. Although the monopole
number is conserved, $\nabla_\mu(n_Mu^\mu)=0$, the field dependence
of the monopole mass leads to a deviation from geodesic motion.
Varying the point-particle action $-\int m(\phi)\,ds$ and using
the metric signature $(-,+,+,+)$, with $u_\mu u^\mu=-1$,
we obtain
\begin{equation}
  u^\nu\nabla_\nu u^\mu=-\left(g^{\mu\nu}
  +u^\mu u^\nu\right)\partial_\nu\ln m.
  \label{eq:forcedgeo}
\end{equation}
Thus, combining number conservation with Eq.~\eqref{eq:forcedgeo},
for the monopole energy-momentum tensor
$T_{(M)}^{\mu\nu}=\rho_M u^\mu u^\nu$ we acquire
\begin{align}
  \nabla_\mu T_{(M)}^{\mu\nu}
  &=m\,u^\nu\nabla_\mu(n_Mu^\mu)+n_Mu^\mu u^\nu
  \partial_\mu m\nonumber\\
  &\quad+n_Mm\,u^\mu\nabla_\mu u^\nu\nonumber\\
  &=-\beta\,\rho_M\,\nabla^\nu\phi. \label{eq:exchange}
\end{align}
On the other hand, the axion evolution equation reads
\begin{equation}
  \Box\phi-V_{,\phi}=\beta\,\rho_M,
  \label{eq:KGcov}
\end{equation}
implying $\nabla_\mu T_{(\phi)}^{\mu\nu}
=+\beta\rho_M\nabla^\nu\phi$, and thus the total energy-momentum
tensor is conserved. Note that baryons, photons and neutrinos do not participate in
the energy exchange considered here. Furthermore, the photon-axion coupling
examined in Sec. \ref{fifthforcesub} below, is assumed to have a negligible
backreaction on the cosmological dynamics.

Equations~\eqref{eq:exchange} and \eqref{eq:KGcov}, supplemented
by Einstein's equations $G_{\mu\nu}=M_{\rm Pl}^{-2}T_{\mu\nu}$,
fully describe the model. Since the underlying gravitational theory is general
relativity,
tensor perturbations propagate at the speed of light, and the
interaction does not introduce additional anisotropic stress
or gravitational slip.

\subsection{Background dynamics}

We consider a spatially flat Friedmann-Robertson-Walker (FRW)
universe with line element $ds^2=a^2(\tau)(-d\tau^2+d\bm{x}^2)$,
where $\tau$ is the conformal time. In this case,
Eqs.~\eqref{eq:exchange} and \eqref{eq:KGcov} become
\begin{align}
  \rho_M'+3\mathcal{H}\rho_M&=\beta\phi'\rho_M\;\equiv\;aQ,
  \label{eq:rhoMbg}\\
  \phi''+2\mathcal{H}\phi'+a^2V_{,\phi}&=-a^2\beta\rho_M,
  \label{eq:KGbg}
\end{align}
where primes and dots denote derivatives with respect to conformal and cosmic time,
respectively, and the conformal Hubble function is given by $\mathcal{H}=a'/a=aH$,
with $H=\dot a/a$ and $H_0$ its present value. We normalize the scale factor to unity
at present, and hence $1+z=a^{-1}$.
The quantity $Q=\beta\rho_M\dot\phi$ describes the energy transfer
between the two dark sectors, with $Q>0$ corresponding to energy
transfer from the axion to the monopoles. Integrating
Eq.~\eqref{eq:rhoMbg} we obtain
\begin{equation}
  \rho_M=3M_{\rm Pl}^2H_0^2\,\Omega_{M,*}\,
  \mathcal{A}(\phi)\,a^{-3},
\end{equation}
where $\Omega_{M,*}$ determines the conserved comoving number
of monopoles, and $\Omega_{M,0}=\Omega_{M,*}\mathcal{A}(\phi_0)$.
Furthermore, the Friedmann equation reads
\begin{equation}
  3M_{\rm Pl}^2\mathcal{H}^2=
  a^2\left(\rho_\gamma+\rho_\nu+\rho_b+\rho_M+
  \rho_\phi+\rho_\Lambda\right),
\end{equation}
with $\rho_\phi=\phi'^2/2a^2+V$ and $p_\phi=\phi'^2/2a^2-V$, while $\rho_\gamma$,
$\rho_\nu$, $\rho_b$ and $\rho_\Lambda$ are the energy densities of photons,
neutrinos, baryons and the cosmological constant, respectively. We also define
$\Omega_X=\rho_X/(3M_{\rm Pl}^2H^2)$.  Introducing the variables
$N=\ln a$, $E=H/H_0$, $\mu=m_\phi/H_0$ and
$\tilde{f}=f_\phi/M_{\rm Pl}$, Eq.~\eqref{eq:KGbg} becomes \cite{Saridakis2026}
\begin{equation}
  u_{NN}+\left(3+\frac{E_N}{E}\right)u_N+
  \frac{\mu^2}{E^2}\sin u
  +\frac{3\Omega_{M,*}e^{-3N}}{\tilde{f}^2E^2}\,
  \mathcal{A}_{,u}=0. \label{eq:KGN}
\end{equation}
  Note that
we maintain an explicit cosmological constant, whose value is
determined by the closure condition $H(a{=}1)=H_0$, once the
remaining parameters and the field evolution are specified.

During radiation domination $\rho_M/H^2\propto a$, and thus
the effect of the monopoles on the axion becomes progressively
more important relative to Hubble friction. Imposing $u=u_i$
at $a_{\rm ini}=10^{-14}$, and solving Eq.~\eqref{eq:KGbg}
for $\mathcal{H}=1/\tau$, keeping only the regular solution,
we obtain the initial axion velocity as
\begin{equation}
  \phi'=-\frac{a^2\beta\rho_M}{2\mathcal{H}}-
  \frac{a^2V_{,\phi}}{5\mathcal{H}}.
  \label{eq:phipini}
\end{equation}
On the other hand, during approximate matter domination
$\rho_M\propto H^2$. Hence, neglecting $u_{NN}$ in the
slow-drift regime, for $H\gg m_\phi$ and   $\epsilon\equiv-\dot H/H^2\simeq3/2$,
Eq.~\eqref{eq:KGN} admits an attracting Hubble-tracking solution
\cite{Bagherian2026,Saridakis2026}, namely
\begin{equation}
  u_N^{\rm tr}=-\frac{2v}{\tilde{f}^{2}}
  \frac{\mathcal{A}_{,u}}{\mathcal{A}}=
  -\frac{2v\,\mathcal{B}}{\tilde{f}},\qquad
  v\equiv\frac{\rho_M}{3M_{\rm Pl}^2H^2}.
  \label{eq:tracking}
\end{equation}
Along this solution $Q/(H\rho_M)=-2v\mathcal{B}^2\le0$,
and thus energy is transferred from the monopoles to the
axion field whenever the transfer is nonvanishing.

In interacting dark-energy scenarios one should distinguish
between two definitions of the dark-energy equation-of-state
parameter. Absorbing the interaction term into the dark-energy
continuity equation \cite{Saridakis2026}, and defining
$\rho_{\rm DE}=\rho_\phi+\rho_\Lambda$, and $w_{\rm
DE}=(p_\phi-\rho_\Lambda)/\rho_{\rm DE}$, we obtain the
effective equation-of-state parameter as
\begin{equation}
  w_{\rm DE}^{\rm eff}=w_{\rm DE}+
  \frac{Q}{3H\rho_{\rm DE}}.
\end{equation}
Introducing $x=\dot\phi/(\sqrt6M_{\rm Pl}H)$, we can write
\begin{equation}
  1+w_{\rm DE}^{\rm eff}=\frac{2x}{\Omega_{\rm DE}}
  \left(x+\frac{\mathcal{B}v}{\sqrt6}\right).
\end{equation}
Since the tracking solution \eqref{eq:tracking} corresponds to
$x_{\rm tr}=-2\mathcal{B}v/\sqrt6$, for $x_{\rm tr}\ne0$ we deduce that
\begin{equation}
  w_{\rm DE}^{\rm eff}<-1\iff
  0<\frac{x}{x_{\rm tr}}<\frac12.
  \label{eq:phantomcond}
\end{equation}
Hence, along exact tracking we have
$1+w_{\rm DE}^{\rm eff}=2\mathcal{B}^2v^2/(3\Omega_{\rm DE})\ge0$.
In order for phantom behavior to be realized, the axion should
evolve in the tracking direction with a velocity of magnitude
smaller than half of the tracking value. Thus, energy transfer
from the monopoles to the axion is necessary, but not sufficient,
for the realization of an effective phantom regime.

Alternatively, assuming separately conserved cold dark matter
with its density normalized at matter-radiation equality, an
observer would infer the apparent dark-energy equation-of-state
parameter \cite{Bagherian2026}
\begin{equation}
  w_{\rm app}=\frac{p_\phi-\rho_\Lambda}
  {\rho_\Lambda+\rho_\phi+\rho_M
  \left[1-\mathcal{A}(u_{\rm eq})/\mathcal{A}(u)\right]},
  \label{eq:wapp}
\end{equation}
where $u_{\rm eq}$ is the value of $u$ at matter-radiation equality.
It is this quantity that should be compared with the $w_0w_a$
parametrization applied to the DESI data.

Finally, let us examine the coupling strength, which determines
the strength of the fifth force (see the next section).
Using $\mathcal{B}=M_{\rm Pl}\,d\ln\mathcal{A}/d\phi$ and
Eqs.~\eqref{eq:ABPS} and \eqref{eq:Aquad}, for the BPS and
quadratic cases we respectively obtain
\begin{align}
  \mathcal{B}_{\rm BPS}&=
  -\frac{\alpha_D^2\,w}{2\pi\tilde{f}
  \left(1+\alpha_D^2w^2\right)},\\
  \mathcal{B}_{\rm quad}&=
  -\frac{\gamma\alpha_D^2\,w}
  {2\pi\tilde{f}\,\mathcal{A}_{\rm quad}}.
\end{align}
For fixed $\tilde{f}$, both expressions are bounded. In
particular, $|\mathcal{B}_{\rm BPS}|$ and
$|\mathcal{B}_{\rm quad}|$ acquire their maximum values at
$\alpha_D|w|=1$ and
$\alpha_D|w|=\sqrt{\sigma_n^2\alpha_D^2+2/\gamma}$, respectively.
Hence, we obtain
\begin{align}
  2\mathcal{B}_{\rm BPS}^2&\le
  \frac{\alpha_D^2}{8\pi^2\tilde{f}^{2}},
  \label{eq:ceilBPS}\\
  2\mathcal{B}_{\rm quad}^2&\le
  \frac{\gamma\alpha_D^2}
  {2\pi^2\tilde{f}^{2}\left(2+\gamma\alpha_D^2\sigma_n^2\right)}.
  \label{eq:ceilquad}
\end{align}
Since $2\mathcal{B}^2$ quantifies the unscreened fifth-force
strength relative to gravity (see Eq.~\eqref{eq:Geff} below), we
deduce that the exact BPS mass reduces the maximum fifth-force
strength by a factor of two with respect to the quadratic
approximation (for $\gamma=1$ and $\sigma_n=0$), independently
of $n_e$ and $u$. Moreover, the quadratic maximum at
$\alpha_D|w|=\sqrt2$ lies outside the validity regime of
the expansion, and thus the BPS expression provides the
physically relevant upper bound.

Conversely, denoting by $\beta_{95}$ an observational upper bound on the unscreened
fifth-force strength $2\mathcal{B}^2$ at 95\% C.L., the condition
\begin{equation}
  \tilde{f}\ge\frac{\alpha_D}{2\pi\sqrt{2\beta_{95}}},
\end{equation}
ensures that $2\mathcal{B}^2\le\beta_{95}$ for any charge
population throughout the cosmological evolution. However,
an observational bound $2\mathcal{B}^2\le\beta_{95}$ implies
the above lower bound on $\tilde{f}$ only for maximal coupling
($\alpha_D|w|=1$). For charge populations with $\alpha_D|w|$
far from unity, for instance $n_e\simeq0$ and small $u$,
smaller values of $\tilde{f}$ are compatible with observations.

\section{Linear cosmological perturbations}
\label{sec:perturbations}

In order to examine the viability of axion-monopole interacting
dark energy, we investigate its behavior at the perturbation level.
We extract the linear perturbation equations in the synchronous
and conformal-Newtonian gauges, including the corresponding
gauge transformations and adiabatic initial conditions, and
examine the effects of the interaction on the growth of matter
perturbations.

\subsection{Perturbation equations and initial conditions}

We consider scalar perturbations around a spatially flat FRW
background, namely
\begin{multline}
  ds^2=a^2\big[-(1+2A)\,d\tau^2+2\partial_iB\,d\tau\,dx^i\\
  +\left\{(1-2\psi)\delta_{ij}
  +2\partial_i\partial_jE\right\}dx^idx^j\big],
\end{multline}
where $A,B,\psi$ and $E$ are the scalar metric perturbations,
and work in Fourier space, with wavenumber $k$.  Following
\cite{MaBertschinger1995}, in the synchronous gauge we have
$A=B=0$, $\psi=\eta$ and $E=-(h+6\eta)/2k^2$, whereas in
the conformal-Newtonian gauge $B=E=0$, $A=\Psi$ and $\psi=\Phi$.
We introduce the density contrasts $\delta_X=\delta\rho_X/\rho_X$
and velocity divergences $\theta_X=ik^jv_j$, where
$v^j=dx^j/d\tau$. Under the coordinate transformation
$\tilde\tau=\tau+T$, $\tilde x^i=x^i+\partial^iL$, we obtain
\begin{align}
  A\to A-T'-\mathcal{H} T,\quad
  &\psi\to\psi+\mathcal{H} T,\nonumber\\
  B\to B+T-L',\quad &E\to E-L,
\end{align}
while $\delta\rho_X\to\delta\rho_X-\rho_X'T$ and
$\delta\phi\to\delta\phi-\phi'T$. Hence, setting
$L=E_{\rm s}$ and $T=-\alpha$, with
\begin{equation}
  \alpha\equiv\frac{h'+6\eta'}{2k^2},
\end{equation}
the transformation from the synchronous to the Newtonian gauge reads
\begin{align}
  \Psi&=\alpha'+\mathcal{H}\alpha,\qquad
  \Phi=\eta-\mathcal{H}\alpha,\nonumber\\
  \delta_X^{\rm N}&=\delta_X^{\rm s}
  +\alpha\frac{\rho_X'}{\rho_X},\qquad
  \theta_X^{\rm N}=\theta_X^{\rm s}+k^2\alpha,\nonumber\\
  \delta\phi^{\rm N}&=\delta\phi^{\rm s}+\alpha\phi'.
  \label{eq:gaugemap}
\end{align}
Note that $\rho_M'/\rho_M=-3\mathcal{H}+\beta\phi'$, and
thus the transformation of the monopole density contrast
differs from that of standard dust matter.

Perturbing the monopole energy density
$\rho_M=n_Mm_M\mathcal{A}(\phi)$, at linear order we obtain
\begin{equation}
  \delta_M=\delta_n+\beta\,\delta\phi,
  \label{eq:deltaMn}
\end{equation}
where $\delta_n=\delta n_M/n_M$ is the number-density contrast,
which due to number conservation satisfies the standard dust
continuity equation. Hence, differentiating Eq.~\eqref{eq:deltaMn},
in the synchronous gauge we acquire
\begin{equation}
  \delta_M'=-\theta_M-\frac{h'}{2}+\beta\,\delta\phi'
  +\beta_{,\phi}\,\phi'\,\delta\phi,
  \label{eq:contS}
\end{equation}
whereas in the Newtonian gauge
\begin{equation}
  \delta_M'=-\theta_M+3\Phi'+\beta\,\delta\phi'
  +\beta_{,\phi}\,\phi'\,\delta\phi.
  \label{eq:contN}
\end{equation}
The last term arises from the field dependence of the coupling
and is absent in constant-coupling quintessence
\cite{Amendola2000}. Furthermore, taking the divergence of
the spatial component of Eq.~\eqref{eq:forcedgeo}, namely
$(mv_i)'=-\mathcal{H}mv_i-m\partial_i\Psi-\partial_im$,
we obtain
\begin{align}
  \theta_M'&=-\left(\mathcal{H}+\beta\phi'\right)\theta_M
  +\beta k^2\delta\phi
  &&\text{(sync.)},\label{eq:eulerS}\\
  \theta_M'&=-\left(\mathcal{H}+\beta\phi'\right)\theta_M
  +k^2\Psi+\beta k^2\delta\phi
  &&\text{(Newt.)}.\label{eq:eulerN}
\end{align}
Comparing with standard dust matter, the above equations
contain an additional velocity-dependent term
$-\beta\phi'\theta_M$, due to the varying monopole mass,
and a fifth-force term $\beta k^2\delta\phi$. Hence, the
monopoles do not follow geodesic motion and one cannot
in general set $\theta_M=0$ in the synchronous gauge.

Concerning the axion field, perturbing Eq.~\eqref{eq:KGcov}
and using
$\delta(\beta\rho_M)=\beta\rho_M\delta_M
+\beta_{,\phi}\rho_M\delta\phi$, in the synchronous gauge
we obtain
\begin{multline}
  \delta\phi''+2\mathcal{H}\delta\phi'
  +\left(k^2+a^2V_{,\phi\phi}
  +a^2\beta_{,\phi}\rho_M\right)\delta\phi\\
  +\frac{h'}{2}\phi'=-a^2\beta\rho_M\,\delta_M,
  \label{eq:KGS}
\end{multline}
while in the Newtonian gauge
\begin{multline}
  \delta\phi''+2\mathcal{H}\delta\phi'
  +\left(k^2+a^2V_{,\phi\phi}
  +a^2\beta_{,\phi}\rho_M\right)\delta\phi\\
  =\phi'\left(\Psi'+3\Phi'\right)
  -2a^2\Psi\left(V_{,\phi}+\beta\rho_M\right)
  -a^2\beta\rho_M\,\delta_M.
  \label{eq:KGN2}
\end{multline}
Inserting  \eqref{eq:deltaMn} and using
$\beta_{,\phi}+\beta^2=\mathcal{A}_{,\phi\phi}/\mathcal{A}$,
we obtain the effective axion mass at fixed monopole number density as
\begin{equation}
  m_{\rm eff}^2=V_{,\phi\phi}
  +\frac{\mathcal{A}_{,\phi\phi}}{\mathcal{A}}\rho_M.
  \label{eq:meff}
\end{equation}
The second term corresponds to the monopole-induced contribution
to the axion mass squared, which tracks $H^2$ during matter
domination \cite{Bagherian2026}. The perturbed axion
energy-momentum tensor gives
\begin{align}
  \delta\rho_\phi&=
  \frac{\phi'\delta\phi'-\Psi\phi'^2}{a^2}
  +V_{,\phi}\delta\phi,\nonumber\\
  \delta p_\phi&=
  \frac{\phi'\delta\phi'-\Psi\phi'^2}{a^2}
  -V_{,\phi}\delta\phi,\nonumber\\
  (\rho_\phi+p_\phi)\theta_\phi&=
  \frac{k^2\phi'\delta\phi}{a^2},
\end{align}
with $\Psi=0$ in the synchronous gauge, while the monopole
contributions are $\delta\rho_M=\rho_M\delta_M$ and
$(\rho+p)\theta=\rho_M\theta_M$, with vanishing pressure
perturbations and anisotropic stress.

Finally, the perturbed Einstein equations acquire their
standard general-relativity form \cite{MaBertschinger1995}. In the synchronous
gauge they read
\begin{align}
  k^2\eta-\tfrac12\mathcal{H}h'&=-4\pi Ga^2\,\delta\rho,\\
  k^2\eta'&=4\pi Ga^2\textstyle
  \sum_X(\rho_X+p_X)\theta_X,\\
  h''+2\mathcal{H}h'-2k^2\eta&=-24\pi Ga^2\,\delta p,
\end{align}
\begin{multline}
  (h+6\eta)''+2\mathcal{H}(h+6\eta)'-2k^2\eta\\
  =-24\pi Ga^2\textstyle\sum_X(\rho_X+p_X)\sigma_X,
\end{multline}
with $\delta\rho$ and $\delta p$   the total energy-density and pressure
perturbations, respectively, while $\sigma_X$ denotes the scalar anisotropic stress
of species $X$.
Furthermore,
 in the Newtonian gauge we have
\begin{align}
  k^2\Phi+3\mathcal{H}(\Phi'+\mathcal{H}\Psi)
  &=-4\pi Ga^2\,\delta\rho,\\
  k^2(\Phi'+\mathcal{H}\Psi)
  &=4\pi Ga^2\textstyle\sum_X(\rho_X+p_X)\theta_X,\\
  k^2(\Phi-\Psi)
  &=12\pi Ga^2\textstyle\sum_X(\rho_X+p_X)\sigma_X,
\end{align}
supplemented by the corresponding trace equation.

Let us now determine the initial conditions. Deep in the
radiation-dominated epoch the metric perturbations follow the
standard growing mode $h=C(k\tau)^2$, with
$\delta_\gamma=-\tfrac23C(k\tau)^2$ \cite{MaBertschinger1995}.
At leading order, the monopole and axion contributions to
the metric can be neglected, since they are suppressed by
$\rho_M/\rho_r\propto\tau$, with $\rho_r$ the radiation energy density. Solving
Eqs.~\eqref{eq:contS},
\eqref{eq:eulerS} and \eqref{eq:KGS} using a power-series
ansatz in $\tau$, expanding $\delta\phi$ to first order in
the coupling and in $V_{,\phi}$, and retaining the leading
nonvanishing terms in $k\tau$, we obtain the regular growing
mode as
\begin{align}
  \delta\phi_{\rm ini}&=
  -\frac{a^2\delta_\gamma}{\mathcal{H}^2}
  \left(\frac18\beta\rho_M+\frac{V_{,\phi}}{140}\right),
  \label{eq:icdphi}\\
  \delta\phi'_{\rm ini}&=
  -\frac{a^2\delta_\gamma}{\mathcal{H}}
  \left(\frac38\beta\rho_M+\frac{3V_{,\phi}}{70}\right),\\
  \theta_{M,{\rm ini}}&=
  \frac{\beta k^2}{\mathcal{H}}
  \left(\frac{\delta\phi^{(M)}}{5}
  +\frac{\delta\phi^{(V)}}{8}\right),\\
  \delta_{M,{\rm ini}}&=
  \tfrac34\delta_\gamma+\beta\,\delta\phi_{\rm ini},
  \label{eq:icdM}
\end{align}
where $\delta\phi^{(M)}$ and $\delta\phi^{(V)}$ denote the
terms of Eq.~\eqref{eq:icdphi} proportional to $\rho_M$ and
$V_{,\phi}$, respectively. These expressions hold independently
of the normalization $C$ and the neutrino fraction. Moreover,
Eq.~\eqref{eq:icdM} implies $\delta_n=\delta_b$ initially,
independently of $\mathcal{A}(u_i)$, at the order considered.

We stress that the axion perturbation cannot be obtained
through a uniform time shift of the background solution.
In particular, the expression
$\delta\phi=-\phi'\delta_\gamma/4\mathcal{H}$ yields the
opposite sign to Eq.~\eqref{eq:icdphi} when the individual
source contributions have the same sign. The reason is that
the synchronous-gauge density perturbations are of order
$k^2\tau^2$, and thus the separate-universe argument cannot
be applied in this way. Lastly, the Newtonian-gauge initial
conditions follow directly from Eq.~\eqref{eq:gaugemap}.

\begin{table}[ht!]
\caption{Derived cosmological parameters for the benchmark models
and $\Lambda$CDM, with fixed $\omega_b=0.0224$,
$\omega_{M,{\rm ini}}=0.120$, $100\theta_s=1.0411$ and one massive neutrino of mass
$0.06$~eV.
For the  amplitude and
spectral index of primordial scalar perturbations, we set
$A_s=2.1\times10^{-9}$ and  $n_s=0.965$,  respectively,
while for the optical depth to reionization we set $\tau_{\rm reio}=0.054$.
$\Omega_m$ is the present total matter density parameter,
and $z_{\rm acc}$ denotes the redshift of the onset of
accelerated expansion.}
\label{tab:bench}
\begin{ruledtabular}
\setlength{\tabcolsep}{3pt}
\begin{tabular}{lcccccc}
Model & $h$ & $\Omega_\Lambda$ & $\Omega_m$ & $\sigma_8$ & $S_8$ & $z_{\rm acc}$\\
\hline
$\Lambda$CDM & 0.671 & 0.683 & 0.317 & 0.811 & 0.834 & 0.63\\
Bench-S      & 0.672 & 0.651 & 0.317 & 0.811 & 0.833 & 0.63\\
Strong-BPS   & 0.683 & 0.696 & 0.304 & 0.821 & 0.826 & 0.66\\
Strong-quad  & 0.686 & 0.697 & 0.300 & 0.824 & 0.824 & 0.68\\
\end{tabular}
\end{ruledtabular}
\end{table}

\begin{figure*}[t]
\centering
\includegraphics[width=0.75\textwidth]{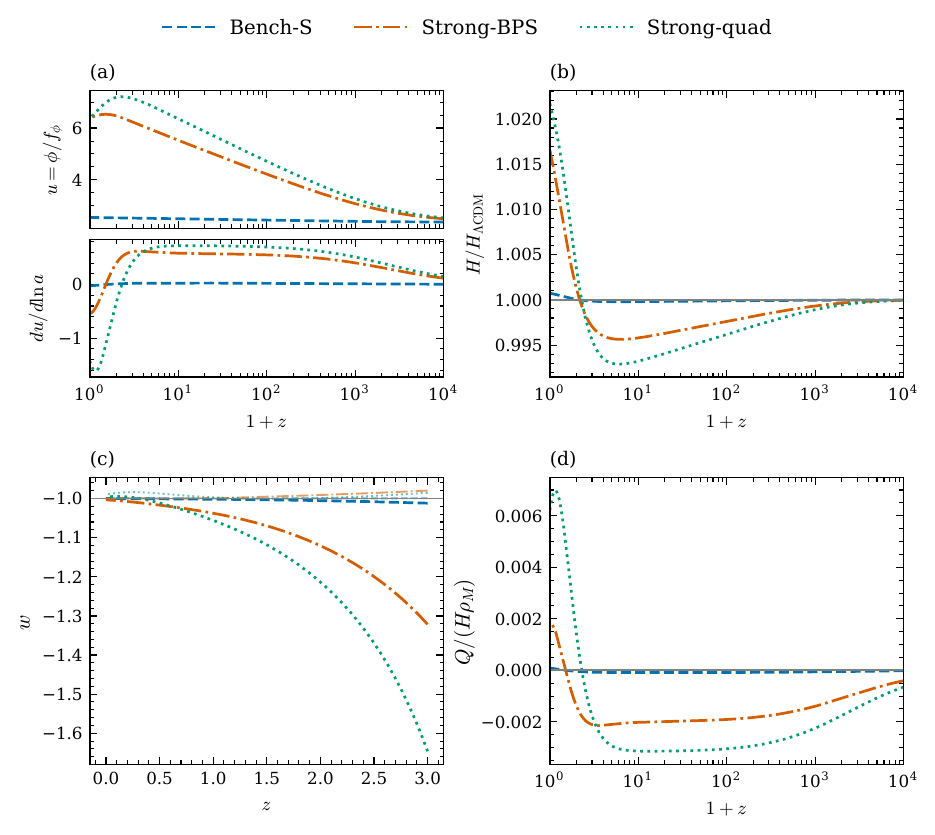}
\caption{\textit{Background evolution for the benchmark models
of Table~\ref{tab:bench}. Bench-S corresponds to the BPS mass
with $n_e=30$, $\tilde{f}=0.461$ and $\mu=0.5$, while
Strong-BPS and Strong-quad correspond to the exact BPS mass
and its quadratic approximation, respectively, with $n_e=20$,
$\tilde{f}=0.1$ and $\mu=4$. In all cases $u_i=3\pi/4$.
(a)~Axion field $u=\phi/f_\phi$ and its velocity $du/d\ln a$.
(b)~Hubble function relative to its $\Lambda$CDM value.
(c)~Apparent equation-of-state parameter $w_{\rm app}$
(thick lines) and   effective equation-of-state parameter
$w_{\rm DE}^{\rm eff}$ (thin lines).
(d)~Normalized energy-transfer rate
$Q/(H\rho_M)=\beta\,d\phi/d\ln a$.}}
\label{fig:background}
\end{figure*}

\begin{figure*}[t]
\centering
\includegraphics[width=0.62\textwidth]{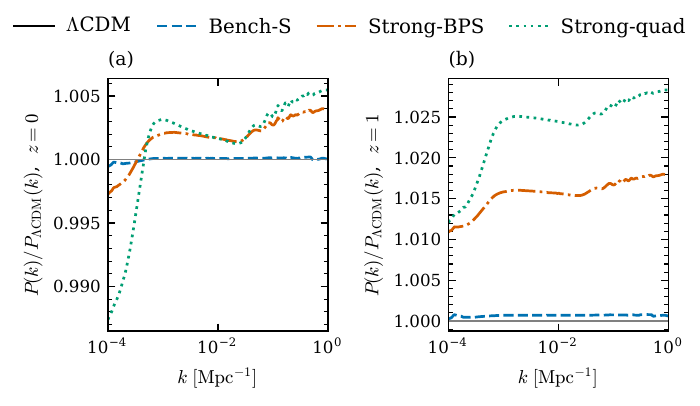}
\caption{\textit{Ratio of the linear matter power spectrum to that of
$\Lambda$CDM for the benchmark models at (a)~$z=0$ and (b)~$z=1$.
Bench-S corresponds to the BPS mass with $n_e=30$,
$\tilde{f}=0.461$ and $\mu=0.5$, while Strong-BPS and
Strong-quad correspond to the exact BPS mass and its quadratic
approximation, respectively, with $n_e=20$, $\tilde{f}=0.1$
and $\mu=4$. In all cases $u_i=3\pi/4$. The corresponding
derived cosmological parameters are listed in Table~\ref{tab:bench}.}}
\label{fig:growth}
\end{figure*}

\begin{figure*}[t]
\centering
\includegraphics[width=0.75\textwidth]{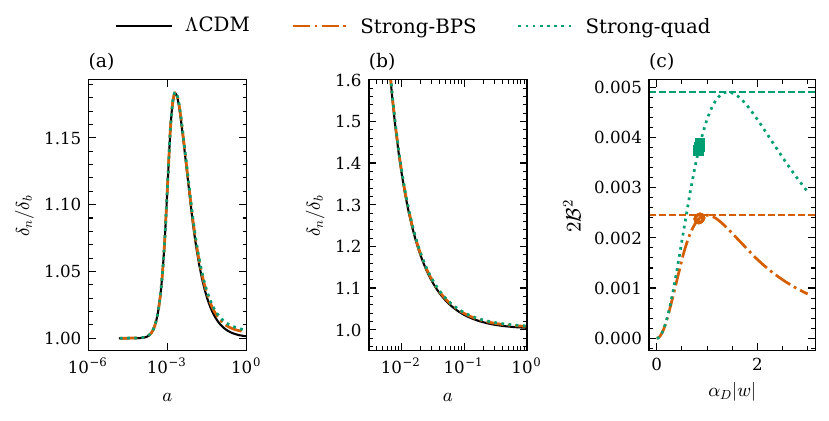}
\caption{\textit{Monopole clustering and fifth-force strength
for the Strong-BPS and Strong-quad benchmark models,
corresponding to the exact BPS mass and its quadratic
approximation, respectively, with $n_e=20$, $\tilde{f}=0.1$,
$\mu=4$ and $u_i=3\pi/4$.
(a),~(b)~Evolution of the monopole-baryon bias
$\delta_n/\delta_b$ at $k=0.01$ and
$0.1\,\mathrm{Mpc}^{-1}$, respectively, compared with
$\delta_{\rm cdm}/\delta_b$ in $\Lambda$CDM.
Panel (b) depicts the evolution after the baryon drag epoch
($a\gtrsim3\times10^{-3}$).
(c)~Relative unscreened fifth-force strength $2\mathcal{B}^2$
as a function of $\alpha_D|w|$ for the two mass expressions.
Dashed lines denote the corresponding analytical upper bounds
\eqref{eq:ceilBPS} and \eqref{eq:ceilquad}, while orange circles
and green squares mark the numerical results for Strong-BPS
and Strong-quad, respectively.}}
\label{fig:fifth}
\end{figure*}

\subsection{Sub-horizon limit and structure growth}

On sub-horizon scales ($k\gg\mathcal{H}$), during matter and
dark-energy domination, we adopt the quasi-static approximation,
neglecting time derivatives of $\Phi$, $\Psi$ and $\delta\phi$
relative to spatial gradients, as well as axion energy density
perturbations. Neglecting neutrino perturbations, setting $\Phi=\Psi$
and using $\delta\rho\simeq\rho_M\delta_M+\rho_b\delta_b$ and
$|\beta\delta\phi|\ll|\delta_n|$, the Poisson equation becomes
\begin{equation}
  k^2\Psi=-4\pi Ga^2\left(\rho_M\delta_n+\rho_b\delta_b\right).
\end{equation}
Similarly, Eq.~\eqref{eq:KGN2}, together with
Eqs.~\eqref{eq:deltaMn} and \eqref{eq:meff}, yields
\begin{equation}
  \left(k^2+a^2m_{\rm eff}^2\right)\delta\phi
  =-a^2\beta\rho_M\,\delta_n.
\end{equation}
Hence, according to Eq.~\eqref{eq:eulerN}, the monopoles
experience the effective potential $\Psi+\beta\delta\phi$,
satisfying
\begin{equation}
  k^2\left(\Psi+\beta\delta\phi\right)
  =-4\pi Ga^2\left[\rho_M\delta_n\frac{G_{\rm eff}}{G}
  +\rho_b\delta_b\right],
\end{equation}
with
\begin{equation}
  \frac{G_{\rm eff}}{G}
  =1+\frac{2\mathcal{B}^2}{1+a^2m_{\rm eff}^2/k^2},
  \label{eq:Geff}
\end{equation}
whereas baryons experience only $\Psi$. Thus, $G_{\rm eff}$
quantifies the effective gravitational interaction between
monopoles, rather than a universal modification of Newton's constant.

For the axion masses considered here,  $m_\phi\lesssim10H_0$,
the estimated values of $a^2|m_{\rm eff}^2|/k^2$ are smaller
than approximately $5\times10^{-2}$ and $5\times10^{-4}$ at
$k=0.01$ and $0.1$\,Mpc$^{-1}$, respectively. Hence, the effective
gravitational coupling is approximately scale-independent,
$G_{\rm eff}/G\simeq1+2\mathcal{B}^2$, with the unscreened
fifth-force strength bounded in the BPS case by
Eq.~\eqref{eq:ceilBPS}.

Combining $\delta_n'=-\theta_M$ with Eq.~\eqref{eq:eulerN},
and using $N=\ln a$, we obtain the coupled growth equations
\begin{align}
\delta_n''+\left(2+\frac{H'}{H}+\beta\phi'\right)\delta_n'
&=\frac32\left[\Omega_M\frac{G_{\rm eff}}{G}\delta_n
+\Omega_b\delta_b\right],\label{eq:growthM}\\
\delta_b''+\left(2+\frac{H'}{H}\right)\delta_b'
&=\frac32\left[\Omega_M\delta_n
+\Omega_b\delta_b\right],\label{eq:growthb}
\end{align}
where primes now denote $d/dN$  and
$\beta\phi'=\mathcal{B}\tilde{f}\,u_N$.

As we can see, the interaction affects the growth of matter
perturbations through three competing effects. Firstly, the
fifth force enhances monopole clustering ($G_{\rm eff}>G$).
Secondly, during matter-era tracking the term
$\beta\phi'=-2v\mathcal{B}^2$ acts as anti-friction, further
enhancing growth. Thirdly, energy transfer from the monopoles
to the axion ($Q<0$) tends to suppress growth by reducing
the late-time monopole energy density relative to that
obtained assuming separately conserved dark matter with
the same early-time density.
Hence, the net effect depends on the full evolution of the
axion field and must be determined numerically.

Furthermore, subtracting Eqs.~\eqref{eq:growthM} and
\eqref{eq:growthb}, and defining the relative density contrast
$\Delta_{Mb}\equiv\delta_n-\delta_b$, we obtain
\begin{equation*}
\Delta_{Mb}''+\left(2+\frac{H'}{H}\right)\Delta_{Mb}'
=\frac32\Omega_M\left(\frac{G_{\rm eff}}{G}-1\right)\delta_n
-\beta\phi'\delta_n'.
\end{equation*}
Thus, even for identical initial density contrasts and
velocities, the interaction generates a relative clustering
bias between monopoles and baryons. Interestingly, the fifth-force
contribution is quadratic in the coupling, whereas the
velocity-dependent contribution can change sign during the
cosmological evolution.

We quantify this differential clustering through the
monopole-baryon bias $b_{Mb}=\delta_n/\delta_b$, and the overall
growth through $f\sigma_8(z)=d\sigma_8/d\ln a$, calculated
from the full linear evolution of total matter perturbations. Here $\sigma_8$ is the
root-mean-square linear matter-density fluctuation within spheres of radius
$8h^{-1}\,{\rm Mpc}$, with $h=H_0/(100\,{\rm km\,s^{-1}\,Mpc^{-1}})$, and
$S_8\equiv\sigma_8\sqrt{\Omega_m/0.3}$, where $\Omega_m$ is the present total matter
density parameter.

\section{Cosmological signatures}
\label{sec:pheno}

In order to examine the observational signatures of axion-monopole
interacting dark energy, we implement the scenario in the Boltzmann
code \textsc{class} v3.4.4 \cite{CLASS_I,CLASS_II}. The axion is
described by the \textsc{class} scalar field with potential
\eqref{eq:V}, while the monopoles are introduced as an additional
species, with energy density determined algebraically from $\phi$
and velocity evolved in both gauges. The cosmological constant is
determined through the closure condition in the background module.

During the implementation we found that the scalar-field perturbation
equation in the Newtonian gauge in the public version of \textsc{class}
lacks the lapse terms $\phi'\Psi'-2a^2\Psi V_{,\phi}$, leading to
differences of order unity between the two gauges for the quintessence
example provided with the code. Although acknowledged by the developers,
this issue remained unresolved in version v3.4.5
\cite{CLASSissue380,CLASSissue670}. We restore the missing terms by
evolving the variable $\chi\equiv\delta\phi'-\phi'\Psi$, in which
the $\Psi'$ terms cancel exactly (see Appendix~\ref{app:classunits}).

We consider three representative models, fixing $\omega_b=0.0224$,
$\omega_{M,{\rm ini}}\equiv h^2\Omega_{M,*}\mathcal{A}(u_i)
=\omega_c^{\Lambda{\rm CDM}}=0.120$ and $100\,\theta_s=1.0411$.
Here $\omega_b=\Omega_{b,0}h^2$ and $\omega_c=\Omega_{c,0}h^2$ are the physical
baryon and cold-dark-matter density parameters, respectively, and $\theta_s$ is the
angular size of the sound horizon at last scattering.
The first (Bench-S) is the BPS benchmark of \cite{Saridakis2026},
with $n_e=30$, $\tilde{f}=0.461$, $\mu=0.5$ and $u_i=3\pi/4$.
The second (Strong-BPS) corresponds to a stronger coupling, with
$n_e=20$, $\tilde{f}=0.1$, $\mu=4$ and $u_i=3\pi/4$, while the
third (Strong-quad) uses the same parameters but the quadratic
mass approximation. The derived cosmological parameters are
presented in Table~\ref{tab:bench}, along with those of $\Lambda$CDM.
Note that Bench-S lies outside the charge range adopted in our
observational analysis and is included for comparison with
the background results of \cite{Saridakis2026}.

In Fig.~\ref{fig:background} we depict the background evolution.
In the strongly coupled models the axion follows the tracking
solution with $u_N\simeq0.6$ during matter domination, in agreement
with Eq.~\eqref{eq:tracking}. Subsequently, it crosses the potential
maximum at $u=\pi$ and reverses its direction of motion at low
redshifts. Hence, the energy transfer, initially taking place from
the monopoles to the axion, reverses direction too. Additionally, the Hubble
function acquires values approximately $0.5\%$ smaller than those
of $\Lambda$CDM at $z\sim5$, and up to $2\%$ larger at present.
Moreover, although the effective dark-energy equation-of-state parameter $w_{\rm
DE}^{\rm eff}$ remains close to $-1$, the apparent one \eqref{eq:wapp} exhibits
strong phantom behavior at $z\gtrsim1$. On the other hand, the
weakly coupled Bench-S model is observationally indistinguishable
from $\Lambda$CDM.

In Fig.~\ref{fig:growth} we depict the linear matter power spectrum. At $z=1$ the
combined effect of
the fifth force and anti-friction enhances the matter power spectrum
by $1.5$--$3\%$. However, this enhancement is largely suppressed
by $z=0$, due to the increased late-time expansion rate and the
reversal of the energy transfer.

Finally, a distinctive signature of the interaction is the different
clustering behavior of monopoles and baryons. As we can see in
panels (a) and (b) of Fig.~\ref{fig:fifth}, the monopole-baryon
bias coincides with $\delta_c/\delta_b$ of $\Lambda$CDM at early
times, exhibiting a small enhancement at late times. Additionally,
in panel (c) we depict the analytical fifth-force bounds derived
in Sec.~\ref{sec:model}, along with the values attained by the
strongly coupled benchmarks. In Strong-BPS the fifth-force strength
reaches the upper bound \eqref{eq:ceilBPS}, namely
$2\mathcal{B}^2\simeq2.4\times10^{-3}$, whereas in Strong-quad
it reaches $2\mathcal{B}^2\simeq3.8\times10^{-3}$, a value
approximately $1.6$ times larger but still below the corresponding
bound \eqref{eq:ceilquad}. Hence, the use of the exact BPS mass
is important for correctly quantifying the effect of the interaction.

\begin{table}[ht!]
\caption{Sampled cosmological and axion-monopole parameters
and their uniform priors for the three dataset combinations.
Without CMB data, $H_0$ (in km\,s$^{-1}$\,Mpc$^{-1}$) is sampled,
whereas with CMB data $\theta_s$ is sampled and $H_0$ is derived.
For $\Lambda$CDM, $\omega_c$ replaces $\omega_{M,{\rm ini}}$
with the same prior. The Planck nuisance parameters follow
the priors of \cite{Planck2018V}.}
\label{tab:priors}
\begin{ruledtabular}
\begin{tabular}{lc}
Parameter & Prior\\
\hline
\multicolumn{2}{l}{\emph{Both models, PP+DESI and PPS+DESI}}\\
$H_0$ & $[50,\,90]$\\
$\omega_b$ & $[0.005,\,0.1]$\\
$\omega_{M,{\rm ini}}$ & $[0.01,\,0.30]$\\
$M_b$ (PPS+DESI only) & $[-20,\,-18]$\\
\hline
\multicolumn{2}{l}{\emph{Both models, PP+DESI+Planck}}\\
$100\,\theta_s$ & $[1.0400,\,1.0438]$\\
$\omega_b$ & $[0.0212,\,0.0236]$\\
$\omega_{M,{\rm ini}}$ & $[0.105,\,0.135]$\\
$\ln(10^{10}A_s)$ & $[2.94,\,3.15]$\\
$n_s$ & $[0.93,\,1.00]$\\
$\tau_{\rm reio}$ & $[0.02,\,0.10]$\\
\hline
\multicolumn{2}{l}{\emph{Axion-monopole model, all data combinations}}\\
$u_i$ & $[-\pi,\,\pi)$\\
$n_e$ & $[0,\,23]$\\
$\log_{10}\tilde{f}$ & $[-2,\,0.5]$\\
$\mu$ & $[0.1,\,10]$, with $\mu\tilde{f}\le1$\\
\end{tabular}
\end{ruledtabular}
\end{table}

\begin{table*}[t]
\caption{Marginalized constraints (mean and 68\% C.L., unless
otherwise indicated), minimum $\chi^2$ differences and logarithmic
Bayes factors relative to $\Lambda$CDM for the three dataset
combinations. The axion-monopole (axmon) results are obtained
using the BPS mass and the prior condition $\mu\tilde{f}\le1$.
$H_0$ is in km\,s$^{-1}$\,Mpc$^{-1}$ and $H_0r_d$ in km\,s$^{-1}$.
PP+DESI constrains $H_0r_d$ rather than $H_0$ independently,
while $S_8$ and $n_s$ are reported only for the CMB-inclusive
combination. For $\Lambda$CDM, the $\omega_{M,{\rm ini}}$ row
corresponds to $\omega_c$. ``Prior'' denotes prior-dominated
parameters.}
\label{tab:results}
\setlength{\tabcolsep}{1.5pt}
\begin{ruledtabular}
\begin{tabular}{lcccccc}
 & \multicolumn{2}{c}{PP+DESI} & \multicolumn{2}{c}{PPS+DESI} &
\multicolumn{2}{c}{PP+DESI+Planck}\\
Parameter & $\Lambda$CDM & axmon & $\Lambda$CDM & axmon & $\Lambda$CDM & axmon\\
\hline
$H_0$ & - & - & $73.8\pm1.0$ & $73.7\pm1.0$ & $68.30\pm0.28$ &
$68.40^{+0.64}_{-0.48}$\\
$\omega_b$ & $0.0226^{+0.0090}_{-0.0050}$ & $0.0226^{+0.0092}_{-0.0051}$ &
$0.0286\pm0.0014$ & $0.0280^{+0.0031}_{-0.0017}$ & $0.0225\pm0.0001$ &
$0.0224\pm0.0002$\\
$\omega_{M,{\rm ini}}$ & $0.122^{+0.021}_{-0.014}$ & $0.135^{+0.016}_{-0.035}$ &
$0.136^{+0.005}_{-0.006}$ & $0.142^{+0.005}_{-0.014}$ & $0.1179\pm0.0006$ &
$0.1196^{+0.0013}_{-0.0017}$\\
$\Omega_m$ & $0.304\pm0.008$ & $0.303\pm0.008$ & $0.305\pm0.008$ &
$0.303\pm0.008$ & $0.3024\pm0.0036$ & $0.3012^{+0.0052}_{-0.0062}$\\
$\Omega_\Lambda$ & $0.696\pm0.008$ & $0.664^{+0.056}_{-0.012}$ & $0.696\pm0.008$ &
$0.662^{+0.059}_{-0.011}$ & $0.698\pm0.004$ & $0.675^{+0.042}_{-0.011}$\\
$H_0r_d$ & $10103\pm67$ & $10068^{+91}_{-70}$ & $10099^{+68}_{-70}$ &
$10068^{+89}_{-72}$ & $10075\pm48$ & $10072^{+93}_{-66}$\\
$S_8$ & - & - & - & - & $0.813\pm0.008$ & $0.822^{+0.010}_{-0.012}$\\
$n_s$ & - & - & - & - & $0.9694^{+0.0031}_{-0.0034}$ & $0.9672^{+0.0040}_{-0.0038}$\\
$u_i$, $n_e$, $\mu$ & - & prior & - & prior & - & prior\\
$2\mathcal{B}^2_0$ (95\% C.L.) & - & $<1.3\times10^{-2}$ & - & $<1.2\times10^{-2}$ &
- & $<5.7\times10^{-3}$\\
$\Delta\chi^2_{\rm min}$ & 0 & $-5.2$ & 0 & $-4.9$ & 0 & $-9.4\pm1$\\
$\ln B$ & 0 & $+0.38\pm0.04$ & 0 & $+0.24\pm0.04$ & 0 & $+0.55\pm0.03$\\
\end{tabular}
\end{ruledtabular}
\end{table*}

\section{Observational constraints}
\label{sec:obs}

In order to examine whether the cosmological signatures discussed
above are compatible with observations, and whether the background-level
preference reported in \cite{Bagherian2026} persists when CMB data are
included, in this section we perform a full likelihood analysis.

\subsection{Data and methodology}

We employ three complementary observational probes. Concerning
type Ia supernovae, we use the Pantheon+ compilation
\cite{PantheonPlus,Brout2022}, comprising 1701 light curves of
1550 spectroscopically confirmed supernovae at $0.001<z<2.26$.
We consider both the uncalibrated sample (PP), marginalizing
analytically over the absolute magnitude, and the sample calibrated
with SH0ES Cepheid distances (PPS) \cite{SH0ES2022}, sampling $M_b$.
In both cases we use the full statistical and systematic covariance.

Furthermore, we use the DESI DR2 BAO measurements \cite{DESI_DR2},
including $D_M/r_d$ and $D_H/r_d$ for luminous red galaxies,
emission-line galaxies, quasars and the Lyman-$\alpha$ forest,
and $D_V/r_d$ for the bright galaxy sample, with the corresponding
correlations.
Here $D_M$, $D_H$ and $D_V$ are the transverse comoving, Hubble and volume-averaged
distances, respectively, and $r_d$ is the sound horizon at the baryon drag
epoch.
Finally, we employ the Planck 2018 likelihoods
\cite{Planck2018V,Planck2018VIII}, including low-$\ell$ TT and EE
($2\le\ell<30$), high-$\ell$ \texttt{plik} TTTEEE
($30\le\ell\le2508$ for TT and $30\le\ell\le1996$ for TE and EE),
and CMB lensing reconstructed from temperature and polarization
($8\le L\le400$).

\begin{table}[t]
\caption{Individual likelihood contributions to the minimum
$\chi^2$ for the axion-monopole (axmon) and $\Lambda$CDM models.
For PP+DESI+Planck the best-fit points are obtained through
direct likelihood maximization, whereas for the late-universe
combinations they correspond to the posterior samples with
the lowest total $\chi^2$. Negative values of
$\Delta\chi^2=\chi^2_{\rm axmon}-\chi^2_{\Lambda{\rm CDM}}$
indicate an improved fit relative to $\Lambda$CDM.
All entries are rounded independently.}
\label{tab:chi2}
\begin{ruledtabular}
\setlength{\tabcolsep}{3pt}
\begin{tabular}{lccc}
Likelihood & axmon & $\Lambda$CDM & $\Delta\chi^2$\\
\hline
\multicolumn{4}{l}{\emph{PP+DESI}}\\
Pantheon+ & 1402.57 & 1405.29 & $-2.72$\\
DESI DR2 BAO & 8.37 & 10.88 & $-2.51$\\
Total & 1410.94 & 1416.17 & $-5.23$\\
\hline
\multicolumn{4}{l}{\emph{PPS+DESI}}\\
Pantheon+ \& SH0ES & 1451.79 & 1454.54 & $-2.75$\\
DESI DR2 BAO & 8.65 & 10.81 & $-2.16$\\
Total & 1460.44 & 1465.36 & $-4.92$\\
\hline
\multicolumn{4}{l}{\emph{PP+DESI+Planck}}\\
Planck low-$\ell$ TT & 23.94 & 22.41 & $+1.53$\\
Planck low-$\ell$ EE & 396.00 & 398.60 & $-2.60$\\
Planck high-$\ell$ TTTEEE & 2344.40 & 2346.50 & $-2.10$\\
Planck lensing & 8.90 & 9.06 & $-0.16$\\
DESI DR2 BAO & 9.17 & 12.21 & $-3.04$\\
Pantheon+ & 1402.70 & 1405.71 & $-3.01$\\
Total & 4185.12 & 4194.49 & $-9.37$\\
\end{tabular}
\end{ruledtabular}
\end{table}

We consider three dataset combinations, namely PP+DESI, PPS+DESI
and PP+DESI+Planck. Without imposing a BBN prior, we sample the
baryon density and calculate the sound horizon $r_d$ self-consistently.
Hence, PP+DESI constrains $H_0r_d$, rather than $H_0$ independently.

The sampled parameters and their priors are presented in
Table~\ref{tab:priors}. We fix $\gamma=1$ and $\alpha_D=0.044$,
such that the instanton-suppressed potential reproduces the dark-energy
scale \cite{Bagherian2026}. Using the symmetries $(u,n_e)\to(-u,-n_e)$
and $(u_i,n_e)\to(u_i+2\pi,n_e+1)$, and the effective-theory
requirement $n_e\lesssim\alpha_D^{-1}$, we restrict the analysis to
$u_i\in[-\pi,\pi)$ and $0\le n_e\le23$. In the numerical analysis, $n_e$ is treated
as a continuous
effective charge offset, approximating a population with a
narrow distribution of charge states.   Moreover, instead of $\omega_c$,
we sample the early monopole density
$\omega_{M,{\rm ini}}=h^2\Omega_{M,*}\mathcal{A}(u_i)$,
which is the relevant quantity constrained by the CMB.

\begin{figure*}[t]
\centering
\includegraphics[width=0.49\textwidth]{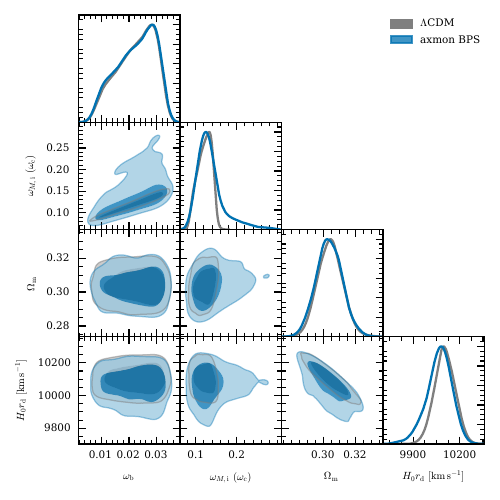}\hfill
\includegraphics[width=0.49\textwidth]{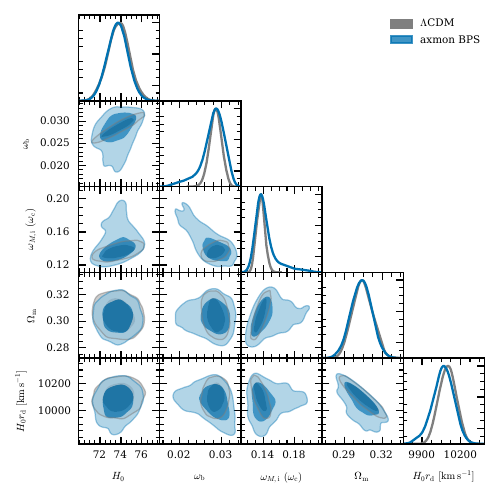}
\caption{\textit{One-dimensional marginalized posteriors and
two-dimensional 68\% and 95\% confidence contours for the
axion-monopole model (blue) and $\Lambda$CDM (grey), using
PP+DESI (left) and PPS+DESI (right). For $\Lambda$CDM,
$\omega_c$ is plotted on the $\omega_{M,{\rm ini}}$ axis.
$\Omega_m$ denotes the present total matter density parameter, excluding the axion
contribution.}}
\label{fig:late}
\end{figure*}

Additionally, we impose $\mu\tilde f\leq 1$, ensuring $2m_\phi^2f_\phi^2\leq
\frac23\rho_{\rm crit,0}$, where $\rho_{\rm crit,0}=3M_{\rm Pl}^2H_0^2$ is the
present critical density, since beyond this limit closure with $\Omega_\Lambda\geq0$
frequently becomes impossible. Samples requiring $\Omega_\Lambda<0$
are rejected. Both cuts are implemented as zero-likelihood regions within the initial
rectangular prior volume, while the prior is renormalized only for the condition
$\mu\tilde f\leq1$.\footnote{The cut
$\mu\tilde{f}\le1$ retains a fraction $0.56386$ of the
$(\mu,\log_{10}\tilde{f})$ prior area, yielding a correction of
$+0.573$ to $\ln Z$, and is applied after sampling for the
late-universe chains. The condition $\Omega_\Lambda\ge0$ is
treated as part of the likelihood without renormalization.}

We use the Metropolis-Hastings sampler of \textsc{cobaya}
\cite{Cobaya,LewisBridle2002}, running four to eight chains per
dataset combination and imposing the Gelman-Rubin criterion
$R-1<0.02$ \cite{GelmanRubin1992}.\footnote{Due to a convergence-check
issue in \textsc{cobaya} v3.6.2, which we reported
\cite{CobayaIssue512}, we independently verified the convergence
of the 2.5\% and 97.5\% quantiles.} We analyze the chains with
\textsc{GetDist} \cite{GetDist} and calculate the Bayesian
evidences using the nested sampler \textsc{nautilus} \cite{Nautilus}.
The statistical preference relative to $\Lambda$CDM is quantified
through $\ln B=\ln Z_{\rm axmon}-\ln Z_{\Lambda{\rm CDM}}$,
with uncertainties estimated from independent evidence calculations.
Best-fit points are obtained through likelihood maximization from
multiple starting points for PP+DESI+Planck, and from the posterior
samples for the late-universe combinations.

\begin{figure*}[t]
\centering
\includegraphics[width=0.8\textwidth]{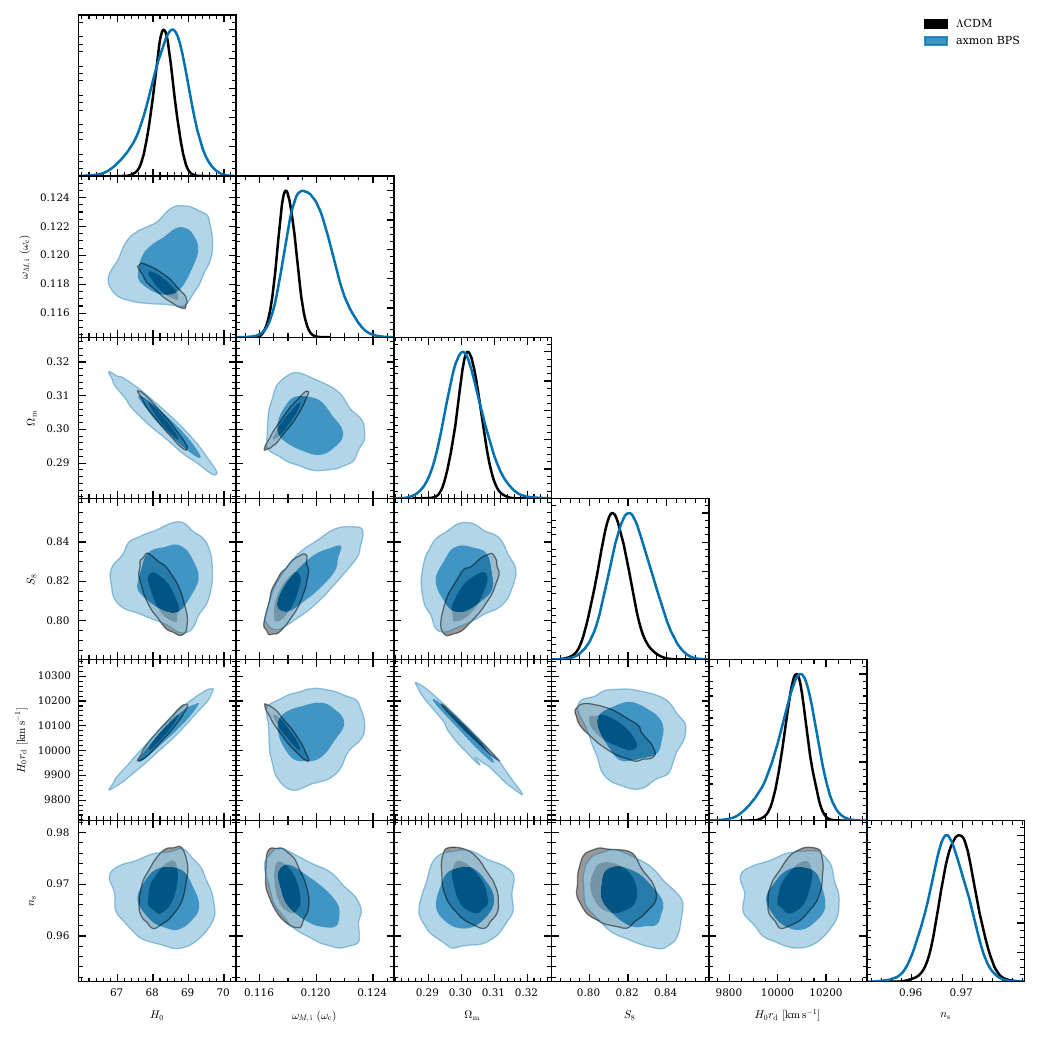}
\caption{\textit{One-dimensional marginalized posteriors and
two-dimensional 68\% and 95\% confidence contours for the
axion-monopole model (blue) and $\Lambda$CDM (black), using
PP+DESI+Planck. For $\Lambda$CDM, $\omega_c$ is plotted on the
$\omega_{M,{\rm ini}}$ axis. $\Omega_m$ denotes the present total
matter density parameter, excluding the axion contribution.}}
\label{fig:CMB}
\end{figure*}

\subsection{Cosmological constraints and model comparison}

In Tables~\ref{tab:results} and \ref{tab:chi2} we present the
observational constraints, Bayes factors and likelihood contributions,
while in Figs.~\ref{fig:late} and \ref{fig:CMB} we depict the
marginalized posteriors.

For PP+DESI the two scenarios yield practically identical
constraints on $\Omega_m$. However, energy transfer from
monopoles to the axion allows for larger early monopole densities
and smaller $\Omega_\Lambda$, giving rise to the posterior tails
in Fig.~\ref{fig:late}. Moreover, $H_0r_d$ shifts by only
$0.4\sigma$ relative to $\Lambda$CDM.

For PPS+DESI, both scenarios accommodate the SH0ES value
$H_0\simeq74$~km\,s$^{-1}$\,Mpc$^{-1}$ at the expense of a
smaller sound horizon, requiring baryon densities significantly
above the BBN value, although the increased early monopole
density also contributes to this reduction. Despite the improved
fits for both late-universe combinations ($\Delta\chi^2_{\rm min}
=-5.2$ and $-4.9$, respectively), the Bayesian evidence remains
inconclusive. Hence, background observations alone cannot
distinguish the two scenarios.

Including CMB data constrains the early monopole density to
$\omega_{M,{\rm ini}}=0.1196^{+0.0013}_{-0.0017}$, slightly
above the $\Lambda$CDM value, whereas $\Omega_m$ decreases
due to energy transfer during matter domination. Moreover,
the axion contribution allows for $0.56<\Omega_\Lambda<0.75$
at 95\% C.L. No standard cosmological parameter has a 95\%
confidence limit within $1\sigma$ of its prior boundary.

As shown in Fig.~\ref{fig:CMB} and Table~\ref{tab:results},
the scenario does not alleviate the Hubble tension, yielding
$H_0=68.40^{+0.64}_{-0.48}$~km\,s$^{-1}$\,Mpc$^{-1}$
($67.1<H_0<69.4$ at 95\% C.L.), with a shift smaller than
$0.5\sigma$ relative to $\Lambda$CDM. Furthermore,
$S_8$ increases to $0.822^{+0.010}_{-0.012}$, mainly due to
the larger early monopole density, slightly worsening the
weak-lensing discrepancy (by less than $1\sigma$).
Since the opposite behavior can arise at fixed early-universe
parameters (Table~\ref{tab:bench}), the resulting shift reflects
the readjustment of cosmological parameters rather than the
fifth force alone.

\begin{figure*}[t]
\centering
\includegraphics[width=0.9\textwidth]{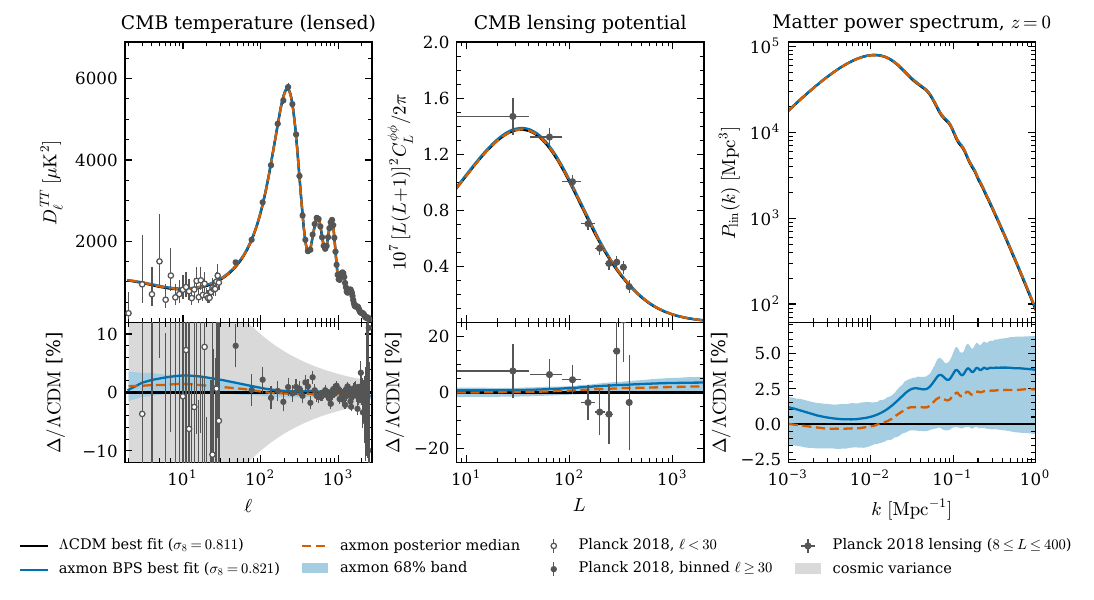}
\caption{\textit{Lensed CMB temperature spectrum (left), CMB
lensing-potential spectrum (center), and linear matter power
spectrum at $z=0$ (right), obtained using PP+DESI+Planck.
Black and blue solid lines correspond to the $\Lambda$CDM
and axion-monopole best fits, respectively, while dashed lines
denote the axion-monopole posterior median. Points represent
Planck 2018 temperature measurements (open circles for
$\ell<30$, binned for $\ell\ge30$) and lensing bandpowers
($8\le L\le400$). The lower panels depict the deviations
relative to the $\Lambda$CDM best fit, including the 68\%
posterior bands, observational residuals and, for the temperature
spectrum, the cosmic-variance band. The matter power spectrum
is not shown at $k\lesssim10^{-3}\,\mathrm{Mpc}^{-1}$, where
it becomes sensitive to the gauge convention.}}
\label{fig:spectra}
\end{figure*}

Concerning the cosmological spectra presented in Fig.~\ref{fig:spectra},
the best-fit temperature spectrum deviates from $\Lambda$CDM
by at most $2.9\%$ at $\ell<30$, within cosmic variance, and
by less than $0.8\%$ at $\ell>800$. The lensing potential
and matter power spectra are enhanced by $1.6\%$ at $L=100$
and $3.6\%$ at $k=0.1$~Mpc$^{-1}$, respectively, while the
posterior median lies closer to $\Lambda$CDM. Although the
best fit lies relatively far along the unconstrained axion
parameter directions ($\mu\simeq6.5$), its spectra remain
within the 68\% posterior bands, except for approximately
half of the temperature multipoles at $\ell<800$.

\begin{figure}[ht!]
\centering
\includegraphics[width=\columnwidth]{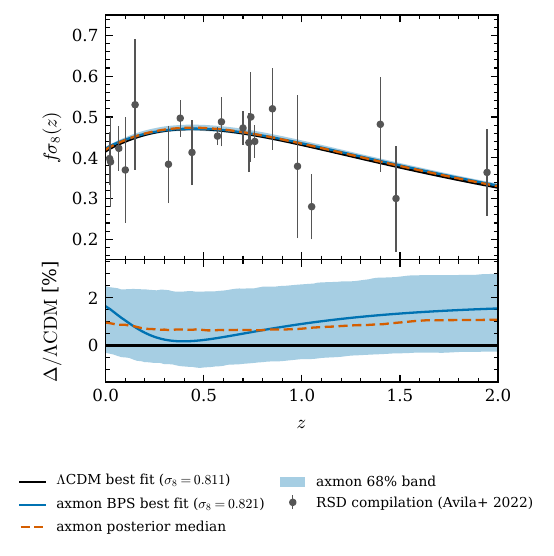}
\caption{\textit{Redshift evolution of $f\sigma_8$ for total matter
perturbations, obtained using PP+DESI+Planck, compared with
the redshift-space-distortion measurements of \cite{Avila2022},
which are not included in the likelihood analysis.
Black and blue solid lines correspond to the $\Lambda$CDM
and axion-monopole best fits, respectively, while the dashed
line and shaded region denote the axion-monopole posterior
median and 68\% interval. The lower panel depicts the
deviations relative to the $\Lambda$CDM best fit.}}
\label{fig:fs8}
\end{figure}

As an independent consistency check, in Fig.~\ref{fig:fs8}
we confront the predicted $f\sigma_8(z)$ with 20
redshift-space-distortion measurements \cite{Avila2022},
assuming independent errors and neglecting Alcock-Paczynski
corrections. We use total matter perturbations, as in
\textsc{class}, although galaxies may exhibit a small
velocity bias due to the monopole fifth force.
For $z\le2$ the deviations from $\Lambda$CDM do not exceed
$1.6\%$ for the best fit and $1.1\%$ for the posterior median,
with the 68\% band spanning $-0.9\%$ to $+3.0\%$.
Since the smallest observational error is $4.9\%$, the two
scenarios are indistinguishable with current growth-rate data,
yielding indicative $\chi^2$ values of $9.0$ and $8.6$ for
axion-monopole interacting dark energy and $\Lambda$CDM,
respectively.

Finally, for PP+DESI+Planck we obtain
$\Delta\chi^2_{\rm min}=-9.4\pm1$,  with comparable contributions from supernovae,
DESI and
Planck ($\Delta\chi^2=-3.01$, $-3.04$ and $-3.33$,
respectively). The minimum occurs near
$n_e\simeq10$, $\log_{10}\tilde{f}\simeq-1.26$ and $\mu\simeq6.5$,
with the uncertainty reflecting the nearly flat likelihood along
the weakly constrained axion parameter directions. Nevertheless,
accounting for the four additional parameters, the Bayes factor
$\ln B=+0.55\pm0.03$ remains inconclusive on the Jeffreys scale.
Hence, the improved fit does not establish a statistical preference
over $\Lambda$CDM.

\subsection{Fifth-force constraints and physical implications}
\label{fifthforcesub}

Comparing the posteriors with their corresponding priors, subject
to the same cuts, we find that without CMB data the axion
parameters remain practically unconstrained
($\sigma_{\rm post}/\sigma_{\rm prior}\ge0.92$), with 95\%
upper limits on $2\mathcal{B}^2_0$ of $1.3\times10^{-2}$
and $1.2\times10^{-2}$ for PP+DESI and PPS+DESI, respectively,
compared with the prior limit of $2.0\times10^{-2}$. Here $\sigma_{\rm post}$ and
$\sigma_{\rm prior}$ denote the posterior and prior standard deviations,
respectively.
However, including Planck data we obtain at 95\% C.L.
\begin{equation}
  2\mathcal{B}^2_0<5.7\times10^{-3},
  \label{eq:fifthbound}
\end{equation}
approximately $2.7$ times stronger than the corresponding
prior limit of $1.55\times10^{-2}$. Hence, the present unscreened
fifth-force strength cannot exceed approximately $0.6\%$ of
the standard gravitational attraction between monopoles.
Furthermore, we obtain $\log_{10}\tilde{f}=-1.16\pm0.38$
($\sigma_{\rm post}/\sigma_{\rm prior}=0.77$), whereas
$u_i$, $n_e$ and $\mu$ remain practically unconstrained
($\sigma_{\rm post}/\sigma_{\rm prior}\ge0.89$).
Although the mean of $2\mathcal{B}^2_0$ is $2.2\times10^{-3}$,
its posterior extends down to zero, and thus
Eq.~\eqref{eq:fifthbound} constitutes an upper bound.

To our knowledge, this is the first monopole fifth-force
constraint obtained from a self-consistent perturbation
analysis with a field-dependent coupling. The estimate of
\cite{Bagherian2026}, based on the constant-coupling analysis
of \cite{Bottaro2024} using CMB and BOSS data, yields
$2\mathcal{B}^2\lesssim5\times10^{-3}$ for $m_\phi<H_0$
and $2\mathcal{B}^2\lesssim2\times10^{-3}$ for $m_\phi=4H_0$.
Our bound is comparable, accounting for the coupling evolution
without galaxy full-shape data. Moreover, Eq.~\eqref{eq:ceilBPS}
implies that for $\tilde{f}\gtrsim0.07$ the bound is satisfied
independently of the charge population, while smaller
$\tilde{f}$ requires $\alpha_D|w|$ to be sufficiently
different from unity at present.

For a fixed distribution of charge states, the population-averaged
coupling corresponds to a mass-weighted average of the individual
couplings, and hence the analytical upper bound
\eqref{eq:ceilBPS} remains valid. However, the observational
constraint obtained here assumes a narrow, time-independent
charge distribution, and its extension to populations undergoing
charge relaxation requires a separate analysis.

\begin{figure}[t]
\centering
\includegraphics[width=0.8\columnwidth]{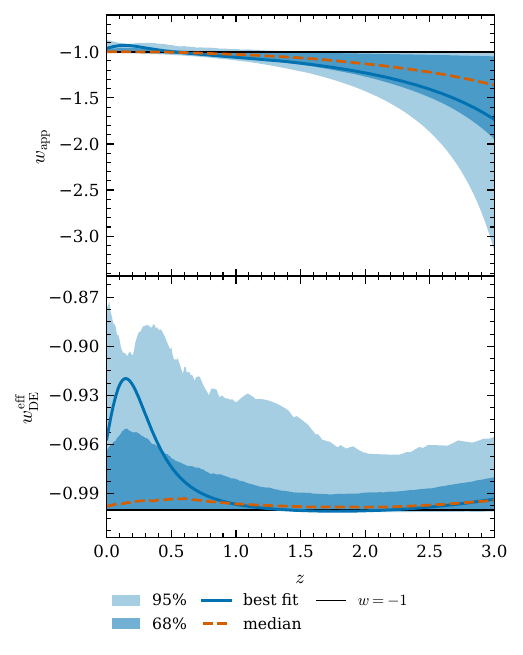}
\caption{\textit{Redshift evolution of the apparent
dark-energy equation-of-state parameter $w_{\rm app}$
given in Eq.~\eqref{eq:wapp} (upper panel) and the   effective
one $w_{\rm DE}^{\rm eff}$ (lower panel), reconstructed from
$2\times10^3$ samples of the PP+DESI+Planck posterior.
Shaded regions denote the pointwise 68\% and 95\% posterior
intervals, while solid and dashed curves correspond to the
best fit and posterior median, respectively. The horizontal
black line marks the phantom divide $w=-1$. Note the different
vertical scales.}}
\label{fig:wapp}
\end{figure}

Concerning the dark-energy equation of state
presented in Fig.~\ref{fig:wapp}, we obtain
$w_{\rm app}(0)=-1.000^{+0.035}_{-0.006}$,
$w_{\rm app}(1)=-1.028^{+0.028}_{-0.036}$ and
$w_{\rm app}(2)=-1.13^{+0.11}_{-0.14}$.
Interestingly, $55\%$ of the posterior draws exhibit an
apparent phantom crossing from $w_{\rm app}>-1$ today to
$w_{\rm app}<-1$ in the past, with median crossing redshift
$z\simeq0.5$ ($z=0.51$ and $w_{\rm app}(0)=-0.96$ for the
best fit). This behavior qualitatively reproduces the DESI DR2
preference within the $w_0w_a$ parametrization, although
$w_{\rm app}(0)<-0.88$ at 95\% C.L. Furthermore, the minimum of
$w_{\rm app}$ over $0\le z\le3$ is strongly anticorrelated
with $2\mathcal{B}^2_0$ (Spearman rank correlation coefficient $-0.830$),
and thus Eq.~\eqref{eq:fifthbound} limits the magnitude of
the apparent phantom behavior. On the other hand, the effective equation-of-state
parameter $w_{\rm DE}^{\rm eff}$ lies between    $-1$ and $-0.86$
at present (95\% C.L.), with deviations below $-1$ of at
most $2\times10^{-3}$ throughout the reconstructed evolution.
Hence, the apparent phantom crossing originates essentially
from the assumption of separately conserved dark matter,
without an appreciable   phantom regime.

An additional observable is cosmic birefringence
\cite{Bagherian2026}.
A photon-axion coupling $-(\alpha_{\rm EM}c_\gamma/8\pi)\theta F\tilde F$, where
$F_{\mu\nu}$ is the electromagnetic field-strength tensor and $\tilde F^{\mu\nu}$ its
dual, induces a CMB polarization rotation by an angle $\beta$ (distinct from the
coupling   \eqref{eq:beta}),
\begin{equation}
  \beta=\frac{\alpha_{\rm EM}c_\gamma}{4\pi}\,
  \Delta\theta_{\rm LSS},\qquad
  \Delta\theta_{\rm LSS}\equiv u_0-\theta_{\rm LSS},
  \label{eq:biref}
\end{equation}
where $\alpha_{\rm EM}$ is the electromagnetic fine-structure constant, $c_\gamma$ is
the photon anomaly coefficient, $u_0$ is the present value of the axion angle, and
$\theta_{\rm LSS}$ is the axion angle averaged over the last-scattering visibility
function   \cite{Bagherian2026}. In this analysis we neglect electromagnetic
backreaction on
the axion evolution, assuming that the cosmologically averaged
source proportional to $\langle F_{\mu\nu}\tilde{F}^{\mu\nu}\rangle$
and the energy transfer to photons are negligible.   For $\alpha_{\rm
EM}=1/137$
and $\beta=0.30^\circ$, the required anomaly coefficient is
$|c_\gamma^{\rm target}|=9.01/|\Delta\theta_{\rm LSS}|$
\cite{Bagherian2026,DiegoPalazuelos2022}. For comparison,
ACT DR6 and joint ACT and Planck analyses yield
$0.215^\circ\pm0.074^\circ$ and $0.277^\circ\pm0.057^\circ$,
respectively \cite{DiegoPalazuelosKomatsu2025,Eskilt2026}.

Without CMB data $|c_\gamma^{\rm target}|$ remains practically
unconstrained, whereas for PP+DESI+Planck we obtain
$\Delta\theta_{\rm LSS}=4.5^{+6.1}_{-3.7}$~rad, positive for
$95\%$ of the posterior. Assuming $\beta=0.30^\circ$, the
median $|c_\gamma^{\rm target}|$ is $2.0$ (68\% interval
$0.85$--$10$), while the field excursion is strongly
anticorrelated with $\log_{10}\tilde{f}$ (Spearman rank correlation coefficient
$-0.829$). Hence, the reported birefringence can be accommodated
with an anomaly coefficient of order unity, in agreement with
\cite{Bagherian2026}. Note that polarization-rotation data are
not included in the likelihood, and thus this prediction is
conditional on the adopted rotation angle, with
$|c_\gamma^{\rm target}|\propto|\beta|$.

Finally, although the best-fit value $n_e\simeq10$ satisfies
the effective-theory bound $n_e\le23$, the preferred axion
decay constants lie almost entirely above $\tilde{f}=0.013$.
Hence, the tension with the axion weak gravity conjecture
\cite{ArkaniHamed2007,Bagherian2026} identified at the background
level persists in the perturbation-level analysis.

\section{Conclusions}
\label{sec:conclusions}

Interacting dark-energy scenarios provide a promising framework
for investigating the dynamical nature of the dark sector and
addressing deviations from $\Lambda$CDM. Nevertheless, their
theoretical realization is challenging, particularly due to
radiative stability and fifth-force constraints. In the present
work we have performed the first investigation of axion-monopole
interacting dark energy at the level of linear perturbations.
In this scenario the interaction arises naturally through the
Witten effect, which renders the mass of dark-matter monopoles
dependent on an ultralight axion constituting the dynamical
dark-energy component.

We derived the complete linear perturbation equations in both
the synchronous and conformal-Newtonian gauges, accounting for
the field dependence of the coupling, alongside the gauge
transformations and adiabatic initial conditions. Moreover,
we showed that structure growth is determined by the competition
between the monopole fifth force, the modification of the
velocity-friction term, and the evolution of the monopole
abundance. Interestingly, the exact BPS dyon mass reduces the
maximum fifth-force strength by a factor of two relative to
the quadratic approximation. Furthermore, although the
effective dark-energy equation of state cannot acquire phantom
values along the tracking solution, a phantom regime can be
realized when the axion evolves in the tracking direction with
a velocity smaller than half the tracking value. Finally, we
implemented the scenario in \textsc{class}, restoring the missing
lapse terms in the Newtonian-gauge scalar-field equation.

Confronting the scenario with Pantheon+ and DESI DR2 data, with
and without SH0ES calibration, we found that it is statistically
indistinguishable from $\Lambda$CDM. Including Planck 2018 data
improves the fit by $\Delta\chi^2\simeq-9$, although the Bayes
factor $\ln B=+0.55$ does not indicate a significant statistical
preference. More importantly, we obtained the first self-consistent
observational constraint on the present monopole fifth-force
strength, namely $2\mathcal{B}_0^2<5.7\times10^{-3}$ at 95\% C.L.
The interaction increases $S_8$ by approximately $1\%$ and
does not alleviate the Hubble tension, while the predicted
growth history remains consistent with redshift-space-distortion
measurements. Additionally, in about half of the posterior
samples the apparent dark-energy equation of state crosses
the phantom divide at $z\simeq0.5$, with $w_{\rm app}(0)<-0.88$ at 95\% C.L., whereas
the
effective equation of state exhibits no appreciable
phantom behavior. Interestingly, the cosmologically allowed field
excursion can accommodate the reported cosmic birefringence
of $\beta\simeq0.3^\circ$
\cite{DiegoPalazuelos2022,DiegoPalazuelosKomatsu2025,Eskilt2026}
with a photon anomaly coefficient of order unity, with a
posterior median of $2.0$.

The distinct clustering of monopoles and baryons constitutes
a particularly interesting prediction of the scenario.
Its investigation using DESI full-shape clustering
\cite{Obied2026}, and upcoming Euclid and Rubin LSST observations,
requires extending the present analysis to nonlinear scales,
through either $N$-body simulations \cite{Zhai2026} or the
effective field theory of large-scale structure. Furthermore,
relaxing the assumption of fixed dyon charge-state fractions
would allow for the investigation of charge relaxation
\cite{Yamada2026} and the possible production and backreaction
of dark radiation. Finally, the tension between the
observationally preferred axion decay constants and the axion
weak gravity conjecture motivates the investigation of possible
ultraviolet completions of the scenario. These investigations are left for future
projects.

\section*{Data availability}
All observational datasets used in this work (Planck 2018, DESI DR2, and Pantheon+)
are publicly available from their respective collaborations. The modified
\textsc{class} code will be made available upon reasonable request.

\begin{acknowledgments}
ENS  acknowledges the contributions of the LISA
CosWG  and  COST
Actions
 CA21106 ``COSMIC WISPers
in the Dark Universe: Theory, astrophysics and experiments'',  CA21136
``Addressing observational tensions in cosmology with
  systematics and fundamental physics (CosmoVerse)'',    CA23130
``Bridging high and low energies in
search of quantum gravity (BridgeQG)'', and CA24101 ``Testing Fundamental
Physics with Seismology''. At the final stage of this work  the authors used
AI tools to enhance readability and language.
 \end{acknowledgments}

\appendix

\section{Implementation in CLASS}
\label{app:classunits}

Throughout this Appendix primes denote derivatives with respect to conformal time.
In \textsc{class}, $\phi$, $V$ and $\rho$ are expressed in
units of $M_{\rm Pl}$, $M_{\rm Pl}^2$ and $3M_{\rm Pl}^2$, respectively (with $V$ and
$\rho$ in Mpc$^{-2}$), such that $\mathcal{H}^2=a^2\sum\rho$.
Hence, the background and perturbation equations, including
the initial conditions, are obtained through
$\beta\to\mathcal{B}$, $\beta_{,\phi}\to\mathcal{B}_{,\phi}$
and $a^2\beta\rho_M\to3a^2\mathcal{B}\rho_M$, with the
analogous replacement for $\beta_{,\phi}\rho_M$. The axion
energy-momentum sources acquire a factor of $1/3$, while
$Q=Q_{\rm phys}/3M_{\rm Pl}^2$.

In the Newtonian gauge we restore the missing lapse terms
\cite{CLASSissue380,CLASSissue670} by evolving
$\chi=\delta\phi'-\phi'\Psi$, which eliminates $\Psi'$
from Eq.~\eqref{eq:KGN2}, yielding
\begin{multline}
\chi'=-2\mathcal{H}\chi+3\phi'\Phi'
-\left(k^2+a^2V_{,\phi\phi}
+3a^2\mathcal{B}_{,\phi}\rho_M\right)\delta\phi\\
-3a^2\mathcal{B}\rho_M\delta_M
-a^2\Psi\left(V_{,\phi}+3\mathcal{B}\rho_M\right).
\label{eq:chi}
\end{multline}
Thus, $\delta\phi'=\chi+\phi'\Psi$,
$\delta\rho_\phi=\tfrac13(\phi'\chi/a^2+V_{,\phi}\delta\phi)$,
and the initial condition is
$\chi=\delta\phi'^{\,\rm s}+\alpha(\phi''-\mathcal{H}\phi')$.
This implementation restores agreement between the two gauges.

The monopoles are implemented as a separate species, evolving
their velocity in both gauges. The axion is initialized at
$a_{\rm ini}=10^{-14}$ using Eq.~\eqref{eq:phipini}, while
$\Omega_\Lambda$ is determined through secant iteration imposing
$H(a{=}1)=H_0$. Furthermore, monopoles contribute to the
non-free-streaming matter density in HYREC-2 \cite{HyRec2020},
avoiding a shift $\Delta z_*\simeq0.5$ in the redshift of photon last scattering.
Finally, the comoving-gauge
matter perturbation used for $P(k)$ includes the interaction term,
$\delta_m^{\rm com}=\delta_m+
(3\mathcal{H}-\mathcal{B}\phi'\rho_M/\rho_m)\theta_m/k^2$.
Here $\delta_m$ and $\theta_m$ are the total matter density contrast and velocity
divergence, respectively.

\bibliography{mybib}

\end{document}